\documentclass[conference]{IEEEtran}
\usepackage{multirow}

\usepackage{cite}
\usepackage{amsmath,amssymb,amsfonts}
\usepackage{algorithm}
\usepackage{algorithmic}
\usepackage{graphicx}
\usepackage{booktabs}
\usepackage{textcomp}
\usepackage{xcolor}
\usepackage{tabularx}
\usepackage{hyperref}
\usepackage{balance}

\begin{document}

\title{Semantic Feature Transferability for Federated
Intrusion Detection in Heterogeneous IoMT
Environments}

\author{
\IEEEauthorblockN{Ngoc-Anh Phung\IEEEauthorrefmark{1}, Huy-Trung Nguyen\IEEEauthorrefmark{2}\IEEEauthorrefmark{4}, Nguyen Duc Minh Quang\IEEEauthorrefmark{3}, and Kou Yamada\IEEEauthorrefmark{1} }
\IEEEauthorblockA{\IEEEauthorrefmark{1}Graduate School of Science and Technology, Gunma University, Japan\\
\IEEEauthorrefmark{2}Research Institute of Posts and Telecommunications, Posts and Telecommunications Institute of Technology, Vietnam\\
\IEEEauthorrefmark{3}Department of Computer Science and Information Technology, La Trobe University, Australia\\
\IEEEauthorrefmark{4}Corresponding author\\
Email: t251f609@gunma-u.ac.jp, trungnh@ptit.edu.vn, quang.nguyen@latrobe.edu.au, yamada@gunma-u.ac.jp}
\vspace{-20pt}
}
\maketitle

\begin{abstract}
Federated learning enables collaborative intrusion detection across Internet of Medical Things (IoMT) deployments without centralizing sensitive patient data. In practice, institutions deploy heterogeneous sensing modalities that produce incompatible feature schemas and institution-specific attack taxonomies with non-overlapping label spaces. A federated model may therefore transfer well for some feature types and attack classes while failing silently for others, with no mechanism to identify which features remain semantically meaningful before deployment. To close this gap, this paper presents a semantic feature transferability framework that organizes heterogeneous IoMT telemetry into canonical semantic categories and evaluates the cross-domain stability of each category using a dual node-edge criterion, which combines the consistency of SHAP-based feature importance rankings with the similarity of feature correlation graphs across domains. Evaluated on three public IoMT datasets using leave-one-domain-out federated training with linear probing, the framework reveals substantial cross-domain degradation, with minority attack classes collapsing while majority classes are preserved. Restricting federated training to stable feature categories improves cross-domain F1 by 0.044 points on CICIoMT2024 and 0.043 points on MedSec-25, validating the criterion as a practical pre-deployment selection tool.
\end{abstract}


\section{Introduction}

The Internet of Medical Things (IoMT) interconnects medical devices,
wearable sensors, and hospital information systems for real-time
patient monitoring \cite{sadhu2022prospect}. As deployments expand,
the continuous transmission of sensitive patient data across
heterogeneous device networks enlarges the attack surface:
adversaries exploit unpatched firmware, weak authentication,
and unencrypted channels to compromise clinical workflows
\cite{dadkhah2024ciciomt}. Unlike conventional IoT, security breaches
in IoMT can directly jeopardize patient safety, elevating intrusion
detection to a primary security requirement for medical device
deployments \cite{sadhu2022prospect}.

Three characteristics make collaborative IoMT intrusion detection
particularly challenging. First, privacy regulations prevent hospitals
from sharing raw telemetry for centralized training
\cite{rieke2020future}. Second, institutions deploy diverse medical
devices and feature extraction pipelines, producing heterogeneous
telemetry representations that cannot be directly aligned across
sites \cite{dadkhah2024ciciomt,mao2025fecograph}. Third, and most
critically, these differences extend beyond statistical non-IID
distributions to fundamentally inconsistent feature schemas, so the
shared feature intersection is a hypothesis rather than a guaranteed
transferable representation
\cite{apruzzese2022cross,cantone2024crossdataset}.

Federated learning (FL) addresses the privacy challenge by enabling
collaborative training without centralizing raw data
\cite{mcmahan2017fedavg}. Recent studies improve FL-based intrusion
detection through non-IID optimization, client selection,
and graph-based representation learning
\cite{mao2025fecograph,quyen2022federated,tahir2022experience,quang2026game}.
However, these works evaluate on partitions sharing compatible feature
schemas, implicitly assuming that shared features remain equally
informative across institutions. This assumption overlooks that
semantically matched features may carry different discriminative
signals across device populations, making it impossible to determine
whether a federated representation will transfer effectively without
first assessing the semantic stability of the shared features
themselves.

To address these limitations, we present a semantic feature
transferability framework that organizes heterogeneous IoMT telemetry
into canonical semantic categories and evaluates their cross-domain
stability through a dual node-edge criterion, enabling pre-deployment
identification of transferable feature groups. The main contributions as follows:
\begin{itemize}
    \item We show that cross-domain performance degradation in federated
    IoMT intrusion detection is highly uneven across attack classes,
    with minority attack classes collapsing under transfer while
    majority classes are largely preserved, revealing a failure mode
    that aggregate metrics alone would mask.
    \item We propose a semantic feature taxonomy together with a dual
    node-edge stability criterion, combining SHAP-based importance
    consistency with feature correlation graph similarity, that
    enables pre-deployment identification of which feature categories
    remain transferable across heterogeneous IoMT domains.
    \item We validate the proposed criterion as a practical selection
    tool, demonstrating that restricting federated training to stable
    feature categories improves cross-domain weighted F1 by 0.044
    points on CICIoMT2024 and 0.043 points on MedSec-25 over the
    complete shared feature intersection.
\end{itemize}

The remainder of the paper is organized as follows. Section II reviews related work. Section III presents the proposed framework. Section IV reports the experimental setup and results. Section V concludes.

\section{Related Work}
\subsection{Federated Learning for IoMT Intrusion Detection}
Federated learning (FL) enables multiple institutions to collaboratively
train a shared model by exchanging local model updates through a central
server, rather than exchanging raw data \cite{mcmahan2017fedavg}.
This property makes FL a natural fit for privacy-preserving intrusion
detection in IoMT, where hospitals cannot share raw traffic due to patient
privacy regulations. Recent studies address practical deployment
challenges including client selection under highly imbalanced non-IID data
\cite{quyen2022federated}, federated intrusion detection for distributed
industrial systems \cite{tahir2022experience}, and graph-based
representation learning for few-shot intrusion detection in heterogeneous
federated environments \cite{mao2025fecograph}. These efforts improve
collaborative learning under statistical heterogeneity while assuming
that participating institutions share a compatible feature space.

\subsection{Cross-Domain Generalization in Intrusion Detection}
In intrusion detection,
domain shift arises when institutions differ in network infrastructure,
traffic patterns, or attack composition, and it is a central obstacle to
deploying a single detector across heterogeneous environments. Empirical
studies confirm that this obstacle is severe in practice, e.g., Apruzzese et
al.~\cite{apruzzese2022cross} showed that within-dataset evaluation
substantially overestimates real-world performance and advocated
cross-evaluation with independent datasets. Cantone et
al.~\cite{cantone2024crossdataset} further demonstrated that performance
degradation persists across modern machine learning detectors,
highlighting dataset heterogeneity as a fundamental challenge. Subsequent
work explored transfer learning and domain adaptation by aligning
heterogeneous feature spaces or learning domain-invariant representations
\cite{ma2023adversarial}, focusing on transferring models after feature
alignment rather than assessing whether the aligned features themselves
remain informative across domains.

\subsection{Heterogeneous Telemetry Representations in IoMT}
Feature heterogeneity is particularly pronounced in IoMT because
institutions differ in monitored devices, sensing modalities, and
clinical workflows. CICIoMT2024 emphasizes protocol-rich network
telemetry from heterogeneous medical devices \cite{dadkhah2024ciciomt}.
WUSTL-EHMS combines network-flow features with physiological
measurements such as heart rate and blood oxygen saturation
\cite{hady2020wustl}. MedSec-25 focuses on multi-stage healthcare attack
scenarios following the MITRE ATT\&CK framework
\cite{almobaideen2025medsec}. Consequently, hospitals rarely produce
identical telemetry representations, exposing only partially overlapping
feature spaces whose transferability cannot be assumed and should be
evaluated before federated collaboration.

\subsection{Research Gap}
The works reviewed above suggest a gap that, to our knowledge, remains
largely unaddressed: FL-based IDSs are typically evaluated under a
compatible feature space, while cross-domain IDSs improve transfer after
feature alignment without assessing whether the aligned features remain
semantically informative. This points to the need for a pre-deployment
assessment of which shared feature groups remain transferable across
heterogeneous IoMT environments. To this end, the next section proposes a
semantic feature taxonomy together with a dual node-edge stability
criterion. The criterion is complementary to advanced aggregation methods and post-hoc representation-alignment methods~\cite{ma2023adversarial}, which operate downstream of the input schema, whereas the proposed criterion selects which shared feature groups enter federated training. Systematic comparison and combination with these methods is deferred to an extended study.

\section{Proposed Framework}
The framework addresses the three gaps identified in Section~II through a four-layer pipeline (Fig.~1) that maps heterogeneous IoMT telemetry to a canonical semantic space, trains per-domain federated models, and evaluates feature transferability before deployment.

Let
S = \{\text{CIC}, \text{WUS}, \text{MED}\}
denote the three IoMT domains, corresponding to CICIoMT2024,
WUSTL-EHMS, and MedSec-25, respectively. For each domain
$s\in\mathcal{S}$,
a projection $\phi_s$ maps raw features to a shared canonical space
$\mathcal{X}\subset\mathbb{R}^{d}$.
Semantic categories are assigned at the input layer before any model training, ensuring that SHAP attributions and interaction weights can be traced back to semantically defined feature groups without ambiguity.
\begin{figure*}
    \centering
    \includegraphics[width=0.75\linewidth]{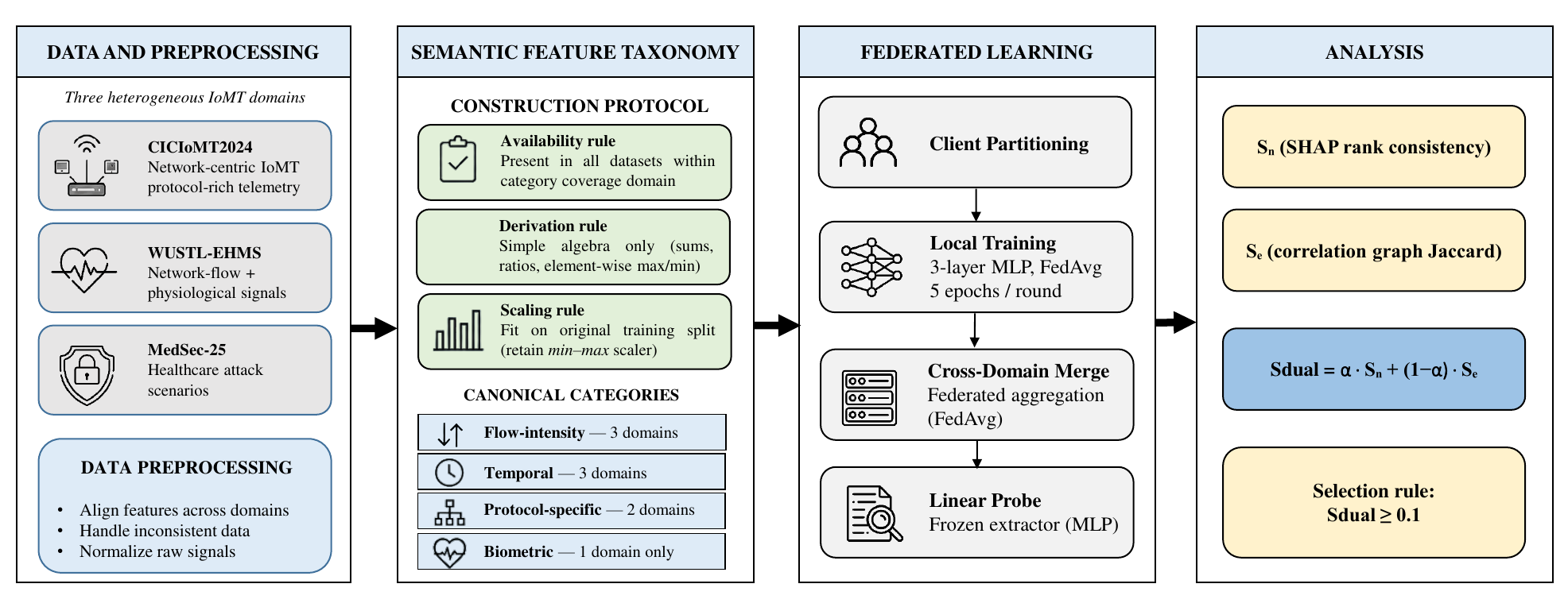}
    \caption{Four-layer pipeline of the proposed framework. }
    \label{fig:method}
\end{figure*}

\subsection{Semantic Feature Taxonomy}

The taxonomy assigns each canonical feature to one of four groups
based on the physical signal it encodes, following the network
measurement convention of classifying flow statistics by their
measurement modality \cite{sperotto2010overview}. This signal-type
basis is preferred over data-driven grouping such as clustering by
correlation or importance, because it produces category assignments
that are stable across datasets with different class distributions
and device populations, a prerequisite for cross-domain
transferability analysis. The four groups and their coverage across
the three IoMT datasets are verified empirically from the canonical
feature schema derived in preprocessing.

\textbf{Construction protocol.} The canonical mapping is governed
by three principles that jointly prevent selection bias, feature
engineering artifacts, and data leakage:

\begin{itemize}
    \item \textit{Availability rule.} Only features present in
    every dataset within a category's coverage domain participate
    in cross-domain evaluation; absent features disqualify the
    transfer configuration entirely, so the mapping is fully
    determined by dataset availability rather than by author
    selection.

    \item \textit{Derivation rule.} Only simple algebraic
    derivations, such as sums, ratios, and element-wise maximum or
    minimum, are permitted to recover semantically equivalent
    features stored under different column conventions. Mean
    packet size in WUSTL-EHMS, for instance, is recovered by
    dividing total bytes by total packet count
    \cite{dadkhah2024ciciomt}.

    \item \textit{Scaling rule.} Each column retains the min-max
    scaler fitted on its dataset's original training split;
    refitting on the canonical subset would replace training
    statistics with subset-specific ones, a form of data leakage.
\end{itemize}

\textbf{Categories and coverage.} The four semantic groups differ
in their coverage across the three IoMT datasets:

\begin{itemize}
    \item \textit{Flow-intensity} (7 features) and
    \textit{temporal} (2 features) are available across all three
    domains, as volume and timing statistics are collected by
    virtually all network flow exporters regardless of device type
    \cite{sperotto2010overview}.

    \item \textit{Protocol-specific} features (5 TCP flag counts)
    are absent from WUSTL-EHMS, whose schema does not expose
    per-flag counts because the embedded monitoring testbed
    operates below the transport layer
    \cite{hady2020wustl}.

    \item \textit{Biometric} features (8 physiological signals)
    exist only in WUSTL-EHMS, which augments network telemetry
    with patient-mounted sensor readings
    \cite{hady2020wustl}; cross-domain evaluation is structurally
    undefined for this category.
\end{itemize}

The resulting three-three-two-one coverage hierarchy is not a
design choice but an empirical consequence of the instrumentation
differences across the three IoMT deployment types, verified from
the datasets themselves.
\subsection{Federated Learning Protocol}

Let $\mathcal{K}_s = \{1, \ldots, K\}$ denote the set of
$K = 3$ clients associated with domain $s \in \mathcal{S}$,
where $\mathcal{S} = \{\text{CIC}, \text{WUS}, \text{MED}\}$.
Each client $k$ holds a local dataset
$\mathcal{D}_k = \{(\mathbf{x}_{k,i}, y_{k,i})\}_{i=1}^{n_k}$,
where $\mathbf{x}_{k,i} \in \mathcal{X} \subset \mathbb{R}^{d}$
is the canonical feature vector and
$y_{k,i} \in \mathcal{C}_s$
is the attack class label. Client partitions follow a Dirichlet
distribution $\mathrm{Dir}(\alpha = 0.5)$ over class
proportions~\cite{hsu2019dirichlet}, inducing realistic non-IID
label skew within each domain. Because label spaces
$\mathcal{C}_s$ are non-overlapping across domains, each domain
is trained independently by minimizing

\begin{equation}
\begin{aligned}
\min_{\mathbf{w}_s}\quad
&
\sum_{k \in \mathcal{K}_s}
\frac{n_k}{n_s}
\mathcal{L}_k(\mathbf{w}_s),\\
\mathcal{L}_k(\mathbf{w}_s)
&=
\mathbb{E}_{(\mathbf{x},y)\sim\mathcal{D}_k}
\!\left[
\ell_{\mathrm{CE}}
\bigl(f(\mathbf{x};\mathbf{w}_s),y\bigr)
\right].
\end{aligned}
\label{eq:fed_objective}
\end{equation}

where $n_s=\sum_{k\in\mathcal{K}_s}n_k$ is the total
training sample count for domain $s$, $f(\cdot;\mathbf{w}_s)$
is the MLP classifier parameterized by $\mathbf{w}_s$,
$\ell_{\mathrm{CE}}$ denotes cross-entropy loss, and
$n_k/n_s$ is the sample-size weight following the FedAvg
aggregation principle~\cite{mcmahan2017fedavg}. 

\textbf{MLP architecture.}
Each client employs a lightweight three-layer MLP with two hidden layers, each consisting of LayerNorm, ReLU, and dropout, followed by a softmax output layer. Hidden widths are scaled according to the input dimension

\begin{equation}
\begin{aligned}
h_1&=\max(64,\min(256,2d)),\\
h_2&=\max(32,\min(128,\lfloor h_1/2\rfloor)).
\end{aligned}
\label{eq:hidden}
\end{equation}

with dropout rates
$p_1=0.3$
and
$p_2=0.2$.
LayerNorm is used because Dirichlet-partitioned clients produce small, class-skewed batches with unreliable batch statistics. 

\textbf{Training procedure.}
Optimization follows FedAvg~\cite{mcmahan2017fedavg}. In each communication round, $K'=6$ clients are sampled uniformly from the nine available clients. Each selected client performs $E=5$ local epochs using Adam ($\eta=3\times10^{-4}$, batch size $128$), after which the server updates

\begin{equation}
\mathbf{w}_s^{\tau+1}
=
\sum_{k\in\mathcal{K}_s^\tau}
\frac{n_k}{n_s^\tau}
\mathbf{w}_k^{\tau+1}.
\label{eq:fedavg}
\end{equation}

Training runs for $T=50$ rounds, and the checkpoint with the highest probe F1 is retained. To mitigate class imbalance, each client applies SMOTE~\cite{chawla2002smote} locally with at most $5000$ synthetic samples per class.

\textbf{Cross-domain merging.}
Each trained model is decomposed into a domain-specific classifier head and a shared feature extractor. Since classifier heads depend on domain-specific label spaces, only feature extractors are merged across source domains by sample-size weighting:

\begin{equation}
\begin{aligned}
\boldsymbol{\theta}_{\mathrm{merge}}
&=
\sum_{s\in\mathcal{S}\setminus\{s'\}}
\frac{n_s}{n_{-s'}}
\boldsymbol{\theta}_s,\\
n_{-s'}
&=
\sum_{s\neq s'}
n_s.
\end{aligned}
\label{eq:merge}
\end{equation}

where $s'$ denotes the held-out target domain. The merged extractor is frozen and evaluated on the target domain via linear probing.

\subsection{Dual Node--Edge Stability Criterion}

The merged extractor is evaluated via linear 
probing~\cite{kornblith2019better}: a randomly initialized 
classification head is trained on 10\% of the target 
domain's training split (stratified by class 
label) while keeping the 
extractor frozen. Freezing the extractor ensures that the 
reported F1 reflects the quality of the transferred 
representation rather than the head's capacity to adapt, 
isolating the transferability signal from target-side 
learning. The probe runs for 20 epochs using Adam with 
learning rate $\mathrm{lr} = 10^{-3}$.

Node stability measures whether the relative 
importance of features within a category is preserved 
across domains. For each trained $w_s^*$, SHAP values are 
computed via GradientExplainer~\cite{lundberg2017shap} 
using 100 background samples and 500 evaluation samples; 
per-feature importance is the mean absolute SHAP value 
averaged equally across classes to avoid majority-class 
dominance. Node stability for category $q$ is defined as

\begin{equation}
S_N(q) = \frac{1}{|\mathcal{P}_q|}
\sum_{(i,j) \in \mathcal{P}_q}
\mathrm{Spearman}\!\left(R_i^q, R_j^q\right),
\end{equation}

where $R_i^q$ denotes the importance ranking of features 
in category $q$ on domain $i$, and $\mathcal{P}_q$ is the 
set of valid domain pairs for $q$. Spearman rank correlation is used because absolute SHAP values are not comparable across domains with different training distributions and class counts, whereas the relative ordering of features within a category should be stable if the category is transferable. 

Edge stability measures whether the pairwise 
dependency structure among features is preserved across 
domains. Existing transferability assessments focus 
exclusively on marginal feature importance, overlooking the 
possibility that features interact differently across 
domains even when their individual importance rankings 
agree. To capture this, a feature correlation graph 
$G_s^q = (V^q, E_s^q)$ is constructed for each domain $s$ 
and category $q$ by placing an undirected edge between 
features $u$ and $v$ whenever $|r_{uv}| \geq \tau$, where 
$\tau = 0.5$ retains moderately to strongly correlated 
pairs. Edge stability is then

\begin{equation}
S_E(q) = \frac{1}{|\mathcal{P}_q|}
\sum_{(i,j) \in \mathcal{P}_q}
\frac{|E_i^q \cap E_j^q|}{|E_i^q \cup E_j^q|},
\end{equation}

where Jaccard similarity compares interaction patterns as sets, so two domains sharing the same strongly correlated pairs yield 
$S_E = 1$ regardless of the individual correlation magnitudes.

\textbf{Dual stability score.} The two components are 
combined as

\begin{equation}
S_{\mathrm{dual}}(q) = \alpha S_N^+(q) + 
(1-\alpha) S_E(q), \quad \alpha = 0.5,
\end{equation}

where $S_N^+(q) = \max(S_N(q), 0)$ clips negative 
Spearman values, which indicate systematic rank reversals 
rather than partial transferability. Sensitivity to $\tau$  and $\alpha$ is reported alongside the main results in Section IV.D. 

\textbf{Pre-deployment cost.} Per-category assessment is dominated by SHAP attribution at $\mathcal{O}(|B|\cdot|E|\cdot|f_q|)$, plus $\mathcal{O}(|f_q|^2)$ for graph construction. With $|B|=100$, $|E|=500$, and $|f_q|\leq 7$, one category completed in under one minute per domain on CPU, negligible against the 50-round training.

\section{Performance Evaluation}

\subsection{Experimental Setup}
Three public IoMT datasets are
used: CICIoMT2024 \cite{dadkhah2024ciciomt}, WUSTL-EHMS
\cite{hady2020wustl}, and MedSec-25 \cite{almobaideen2025medsec}.
Table~\ref{tab:datasets} summarizes their characteristics, including
consolidated attack taxonomies, dominant class proportions, and
semantic category coverage. Each dataset is split 80\%/20\% into
training and test partitions; the test partition is untouched during
training and used only for final evaluation. Within each domain
$s \in \mathcal{S}$, the training partition is distributed across
$K = 3$ clients using a Dirichlet distribution,
$\mathrm{Dir}(\alpha = 0.5)$ \cite{hsu2019dirichlet}, to simulate
realistic non-IID data. Attack labels are harmonized independently
per dataset as shown in Table~\ref{tab:datasets}, and all features
are normalized with a MinMaxScaler fitted exclusively on the
corresponding training partition, following the scaling rule in
Section~III-A.

All models are implemented in PyTorch and trained on CPU, following
the MLP architecture in Section~III-B. Local optimization uses Adam
($\text{lr}=3\times10^{-4}$, batch size $128$, $5$ local epochs per
round) over $50$ communication rounds. Each client applies SMOTE
\cite{chawla2002smote} locally, capped at $5{,}000$ synthetic samples
per class. All experiments are repeated over five random seeds
$\{42,7,123,2024,99\}$; results are reported as mean $\pm$ std.

\begin{table*}[t]
\centering
\caption{Summary of experimental datasets and feature mapping.}
\label{tab:datasets}
\begin{tabularx}{\textwidth}{lccccXX}
\toprule
\textbf{Dataset} &
\textbf{Feat.} &
\textbf{Classes} &
\textbf{Attack Categories} &
\textbf{Coverage} &
\textbf{Train} &
\textbf{Test} \\
& (Orig $\rightarrow$ Canon) &
(Fine $\rightarrow$ Cons.) &
(Dominant class \%) &
(Groups) & & \\
\midrule
CICIoMT2024
& 44 $\rightarrow$ 9
& 51 $\rightarrow$ 6
& Benign, DDoS, DoS, MQTT, Recon, Spoofing (balanced)
& FI, T, PS
& 266{,}047
& 1{,}614{,}182 \\
\addlinespace
WUSTL-EHMS
& 35 $\rightarrow$ 9
& 3 $\rightarrow$ 3
& Normal (87.5\%), Data Alter., Spoofing
& FI, T, BIO
& 13{,}054
& 3{,}264 \\
\addlinespace
MedSec-25
& 75 $\rightarrow$ 9
& 5 $\rightarrow$ 5
& Benign, Exfiltration, Initial Access, Lateral, Recon (72.4\%)
& FI, T, PS
& 443{,}627
& 110{,}907 \\
\bottomrule
\end{tabularx}
\vspace{2mm}
\begin{flushleft}
\small
FI = Flow-Intensity, T = Temporal, PS = Protocol-Specific, BIO = Biometric.
\end{flushleft}
\end{table*}

\subsection{Evaluation Metrics}
Cross-domain detection performance is evaluated with a
class-frequency-weighted macro-F1 score,
\begin{equation}
\mathrm{F1}_w=
\frac{\sum_{c\in\mathcal{C}}\omega_c\,\mathrm{F1}_c}
{\sum_{c\in\mathcal{C}}\omega_c},
\qquad
\omega_c=
\begin{cases}
2, & n_c/n<0.10,\\[2pt]
1, & \text{otherwise},
\end{cases}
\label{eq:weighted_f1}
\end{equation}
where $n_c/n$ is class $c$'s share of training samples; minority
classes are weighted twice as heavily as majority classes to
emphasize rare attack detection. Accuracy is omitted, since label
spaces differ across datasets. Per-class degradation is defined as
\begin{equation}
\Delta_c(s \rightarrow s') =
\mathrm{F1}_c^{\mathrm{cross}}(s \rightarrow s') -
\mathrm{F1}_c^{\mathrm{in}}(s'),
\label{eq:degradation}
\end{equation}
where $\mathrm{F1}_c^{\mathrm{cross}}$ is obtained by linear probing
a frozen, cross-domain-merged extractor (Section~III-B) and
$\mathrm{F1}_c^{\mathrm{in}}$ is the in-domain baseline; negative
$\Delta_c$ indicates degradation under transfer. Feature
transferability is quantified using $S_N$, $S_E$, and $S_{\text{dual}}$
as defined in Section~III-C.

\subsection{Cross-Domain Degradation Map}
Table~\ref{tab:degradation} compares in-domain and cross-domain
performance across the three IoMT datasets. Cross-domain transfer
consistently reduces weighted F1 on every target domain, and
degradation is highly uneven across classes. On CICIoMT2024,
MQTT\_Attack degrades most ($\Delta=-0.685$), while Spoofing changes
only slightly because its in-domain F1 is already low. On
WUSTL-EHMS, both attack classes collapse to exactly zero F1 while
Normal improves, indicating strong majority-class bias; a similar
pattern appears on MedSec-25, where Exfiltration and
Lateral\_Movement collapse but Reconnaissance remains stable.

The exact-zero entries (Data Alteration, Spoofing, Exfiltration, Lateral Movement) reflect complete non-detection under every seed: the frozen extractor never observes the target domain's minority classes during pretraining, so the linear probe on 10\% of target data cannot recover separability. Identical zeros across all five seeds are the expected signature of this collapse under the non-overlapping label spaces \( C_s \) (Section III-B).

Overall, degradation is strongly class dependent: minority attack
classes consistently collapse, whereas majority classes are largely
preserved or improved. This motivates the per-category analysis in
Section~\ref{sec:validation}, which examines whether degradation
also varies systematically across semantic feature groups.

\begin{table}[!t]
\caption{Per-class F1 under in-domain and cross-domain evaluation.
$\Delta = \text{F1}^{\text{cross}} - \text{F1}^{\text{in}}$;
negative values indicate degradation under transfer.
Results are mean\,$\pm$\,std across five seeds.}
\label{tab:degradation}
\centering\footnotesize\setlength{\tabcolsep}{4pt}
\renewcommand{\arraystretch}{1.1}
\begin{tabularx}{\columnwidth}{@{}llccc@{}}
\toprule
\textbf{Target} & \textbf{Class} &
$\text{F1}^{\text{in}}$ & $\text{F1}^{\text{cross}}$ & $\Delta$ \\
\midrule
\multirow{6}{*}{CICIoMT2024} & Benign          & 0.842±0.004 & 0.236±0.132 & $-0.606$ \\
 & DDoS                                         & 0.629±0.107 & 0.286±0.355 & $-0.343$ \\
 & DoS                                          & 0.402±0.026 & 0.325±0.164 & $-0.077$ \\
 & MQTT\_Attack                                 & 0.943±0.004 & 0.258±0.059 & $-0.685$ \\
 & Reconnaissance                               & 0.931±0.001 & 0.475±0.020 & $-0.456$ \\
 & Spoofing                                     & 0.196±0.003 & 0.167±0.062 & $-0.029$ \\
\midrule
\multirow{3}{*}{WUSTL-EHMS} & Data Alteration  & 0.940±0.030 & 0.000±0.000 & $-0.940$ \\
 & Normal                                       & 0.629±0.052 & 0.933±0.000 & $+0.305$ \\
 & Spoofing                                     & 0.189±0.007 & 0.000±0.000 & $-0.189$ \\
\midrule
\multirow{5}{*}{MedSec-25} & Benign            & 0.788±0.004 & 0.133±0.154 & $-0.655$ \\
 & Exfiltration                                 & 0.616±0.019 & 0.000±0.000 & $-0.616$ \\
 & Initial\_Access                              & 0.650±0.026 & 0.140±0.072 & $-0.510$ \\
 & Lateral\_Movement                            & 0.550±0.009 & 0.000±0.000 & $-0.550$ \\
 & Reconnaissance                               & 0.920±0.002 & 0.852±0.005 & $-0.069$ \\
\bottomrule
\end{tabularx}
\end{table}

\subsection{Per-Category Stability and Deployment Guideline Validation}
\label{sec:validation}

Table~\ref{tab:stability} reports cross-domain F1 alongside node
stability ($S_N$), edge stability ($S_E$), and the dual score
($S_{\text{dual}}$) for each semantic category. All categories yield
non-positive $S_N$ before clipping, indicating that SHAP importance
rankings are not preserved across IoMT domains; marginal feature
importance is therefore largely dataset-specific, and $S_N^+(q)=0$
for every category. This has two consequences. First, it makes edge
stability the sole determinant of category ordering: $S_{\text{dual}}$
reduces to a scaled version of $S_E$, so the selection rule reported
below is insensitive to the weighting parameter $\alpha$. Second, it
functions as an ablation of the dual criterion: a node-only
variant ($S_N$ alone) would assign every category an identical,
uninformative score and therefore could not distinguish transferable
from non-transferable categories, whereas the edge-based component
alone reproduces the full ordering in Table~\ref{tab:stability}. This
indicates that the structural term
is the component of $S_{\text{dual}}$ responsible for the deployment
gains reported below. 

Flow-intensity and temporal achieve comparable cross-domain F1
(0.171 vs.\ 0.168), yet their dual stability scores differ markedly
(0.029 vs.\ 0.167), showing that predictive performance alone does
not capture structural transferability. Protocol-specific attains
the highest cross-domain F1 (0.266); this should be read cautiously,
since the category spans only two domains and therefore experiences
less cross-domain heterogeneity than the three-domain categories.

\begin{table}[!t]
\centering
\caption{Per-category stability scores and cross-domain F1.
$S_N$ = node stability (Spearman $\rho$, mean across domain pairs);
$S_E$ = edge stability (Jaccard, $\tau = 0.5$); $S_{dual}$ = dual
score ($\alpha = 0.5$, $S_N^+ = 0$ for all categories);
$F1_{cross}$ = overall weighted F1 across held-out domains.}
\label{tab:stability}
\begin{tabular}{lccccc}
\toprule
\textbf{Category} & \textbf{Cov.} & $S_N$ & $S_E$ & $S_{dual}$ & $F1_{cross}$ \\
\midrule
Flow-intensity & 3 & $-0.167$ & 0.059 & 0.029 & 0.171 \\
Temporal & 3 & $-0.333$ & 0.333 & 0.167 & 0.168 \\
Protocol-specific & 2 & 0.000 & 0.333 & 0.167 & 0.266 \\
Biometric & 1 & \multicolumn{4}{c}{(undefined, 1-domain)} \\
\bottomrule
\end{tabular}
\end{table}

Table~\ref{tab:deployment} validates the deployment guideline by
comparing the transferable-only configuration
($S_{\text{dual}} \geq 0.1$) against the all-features baseline. Restricting federated
training to transferable categories improves weighted cross-domain F1
by 0.044 on CICIoMT2024 and 0.043 on MedSec-25; WUSTL-EHMS is unchanged, since only temporal features meet the threshold and the
dataset is dominated by the majority class.\\
These patterns admit an operational reading. The uneven degradation 
in Table II implies that reporting only aggregate weighted F1 
would mask complete non-detection on the very attack classes an 
IDS is deployed to catch, so cross-domain evaluation in 
heterogeneous IoMT should always be examined at the per-class 
level. Because a missed exfiltration or lateral-movement event can enable a full patient-data breach, the zero-F1 collapse on these minority classes (Table~II) matters more than aggregate weighted F1 conveys. The $+0.044$ and $+0.043$ gains should therefore be read as reduced false-negative exposure on rare but high-impact classes, positioning the criterion as pre-deployment risk screening rather than an accuracy booster. The uniform non-positivity of $S_N$ across categories of different widths (2, 5, and 7 features) and domain-pair counts suggests a structural property of the taxonomies rather than an artifact of the SHAP background or evaluation sample size; the discriminative role of a canonical feature appears to be shaped by the attack taxonomy that trained it, so marginal SHAP rankings encode taxonomy-specific saliency rather than transferable feature semantics. A controlled ablation across these hyperparameters is left to future work.\\
Edge stability is stable
for $\tau \in \{0.3, 0.5\}$; only $\tau = 0.7$ yields a degenerate
temporal graph with empty edge sets, motivating $\tau = 0.5$
throughout. A systematic comparison against alternative selection heuristics
(e.g., importance-only ranking or random category subsets) is left
to future work.

\begin{table}[t]
\centering
\caption{Deployment guideline validation. Transferable-only
restricts to $S_{dual} \geq 0.1$: protocol-specific for CICIoMT2024
and MedSec-25, temporal for WUSTL-EHMS.
$\Delta = F1_{trans} - F1_{all}$; positive values favor
transferable-only.}
\label{tab:deployment}
\begin{tabular}{lccc}
\toprule
\textbf{Target} & $F1_{all}$ & $F1_{trans}$ & $\Delta$ \\
\midrule
CICIoMT2024 & $0.288 \pm 0.062$ & $0.332 \pm 0.059$ & $+0.044$ \\
WUSTL-EHMS & $0.187 \pm 0.000$ & $0.187 \pm 0.000$ & $0.000$ \\
MedSec-25 & $0.157 \pm 0.029$ & $0.200 \pm 0.022$ & $+0.043$ \\
\bottomrule
\end{tabular}
\end{table}

\section{Conclusion}

This paper asked whether the shared feature intersection across 
IoMT institutions can be assumed transferable, and answered by 
organizing heterogeneous telemetry into a canonical semantic 
taxonomy and introducing a stability criterion that examines both 
marginal importance and structural dependency. Cross-domain 
degradation proved uneven, with minority attack classes collapsing 
while majority classes were preserved, showing that aggregate 
metrics can mask silent failures. Marginal importance, structural 
dependency, and predictive performance emerged as decoupled 
dimensions of transfer behavior, so no single metric characterizes 
transferability alone; structural dependency stability is the one 
that carries actionable signal for pre-deployment selection. Linear probing isolates transferred representation quality; in deployment, per-category $S_{\text{dual}}$ can guide adaptation, keeping high-score categories frozen and prioritizing low-score categories for target-side fine-tuning. The 
findings should be read as exploratory given the limited number 
of publicly available IoMT domains. The criterion scales quadratically in domain count, remaining tractable for federations of tens of institutions. Extension to additional sensing modalities, richer attack taxonomies, and non-linear adaptation layers is left for future work.

\bibliographystyle{IEEEtran}
\bibliography{references}
\end{document}